\documentclass[journal]{IEEEtran}

\usepackage{amsmath,amsfonts}
\usepackage{listings}
\usepackage{colortbl}
\usepackage{multirow}
\usepackage{natbib}
\setcitestyle{comma,numbers,sort&compress}
\usepackage{booktabs}
\usepackage[nameinlink]{cleveref} %
\usepackage{import}
\usepackage{algorithmic}
\usepackage{array}
\usepackage[caption=false,font=normalsize,labelfont=sf,textfont=sf]{subfig}
\usepackage{textcomp}
\usepackage{stfloats}
\usepackage{url}
\usepackage{verbatim}
\usepackage{graphicx}
\usepackage[normalem]{ulem}
\usepackage{balance}
\usepackage{todonotes}
\usepackage{xcolor}
\usepackage{comment}

\def\BibTeX{{\rm B\kern-.05em{\sc i\kern-.025em b}\kern-.08em
T\kern-.1667em\lower.7ex\hbox{E}\kern-.125emX}}

\crefname{section}{Section}{Sections}
\crefname{equation}{Equation}{Equations}
\crefname{figure}{Fig.}{Figures}
\crefname{table}{Table}{Tables}
\renewcommand{\cite}[1]{~[\citenum{#1}]}
\definecolor{gray90}{gray}{0.9} %
\begin{document}

\title{Front-End Dependence Chain Extraction\\for Runahead Execution}

\author{Yanru Lin, Hiroshi Sasaki%
\thanks{© 2026 IEEE.  Personal use of this material is permitted.  Permission from IEEE must be obtained for all other uses, in any current or future media, including reprinting/republishing this material for advertising or promotional purposes, creating new collective works, for resale or redistribution to servers or lists, or reuse of any copyrighted component of this work in other works.
DOI: \protect\url{https://doi.org/10.1109/LCA.2026.3766737}.}}

\maketitle

\begin{abstract}

Advanced runahead execution variants improve processor performance by pre-executing the dependence chains of performance-critical \emph{delinquent} instructions (either loads or branches) to issue precise prefetches or branch pre-computations.
History-based approaches extract these chains from recent execution history, whose finite window captures neither unobserved control-flow paths nor producers lying beyond its reach, so pre-execution diverges when required instructions are missing.
We propose a hardware-based extraction method that briefly borrows the front-end stages of the processor to collect the relevant code region---including paths absent from recent execution history---and constructs dependence chains from it.
For delinquent loads, our method improves performance by up to 19.1\% (6.0\% on average) over an idealized baseline that restricts pre-execution to a 768-instruction history window and assumes zero extraction latency.
It also outperforms Decoupled Vector Runahead (DVR) on six of eight benchmarks, whereas DVR performs better on the other two, where it achieves higher memory-level parallelism.

\end{abstract}

\section{Introduction}\label{sec:introduction}

Runahead execution continues execution during long-latency stalls to prefetch future memory accesses\cite{runahead}.
Selective approaches pre-execute the dependence chains producing the operands of delinquent loads or branches to generate prefetches or branch outcomes.

History-based approaches identify chains by walking backward through buffered retired instructions\cite{branch_runahead,tea}.
Their finite history covers only observed paths, and repeated dynamic instructions can fill the buffer before all producers are captured.
Pre-execution can therefore diverge when a later iteration requires instructions absent from the recorded history.

\begin{figure}[t]
  \centering
  \centerline{\includegraphics[width=1.0\linewidth]{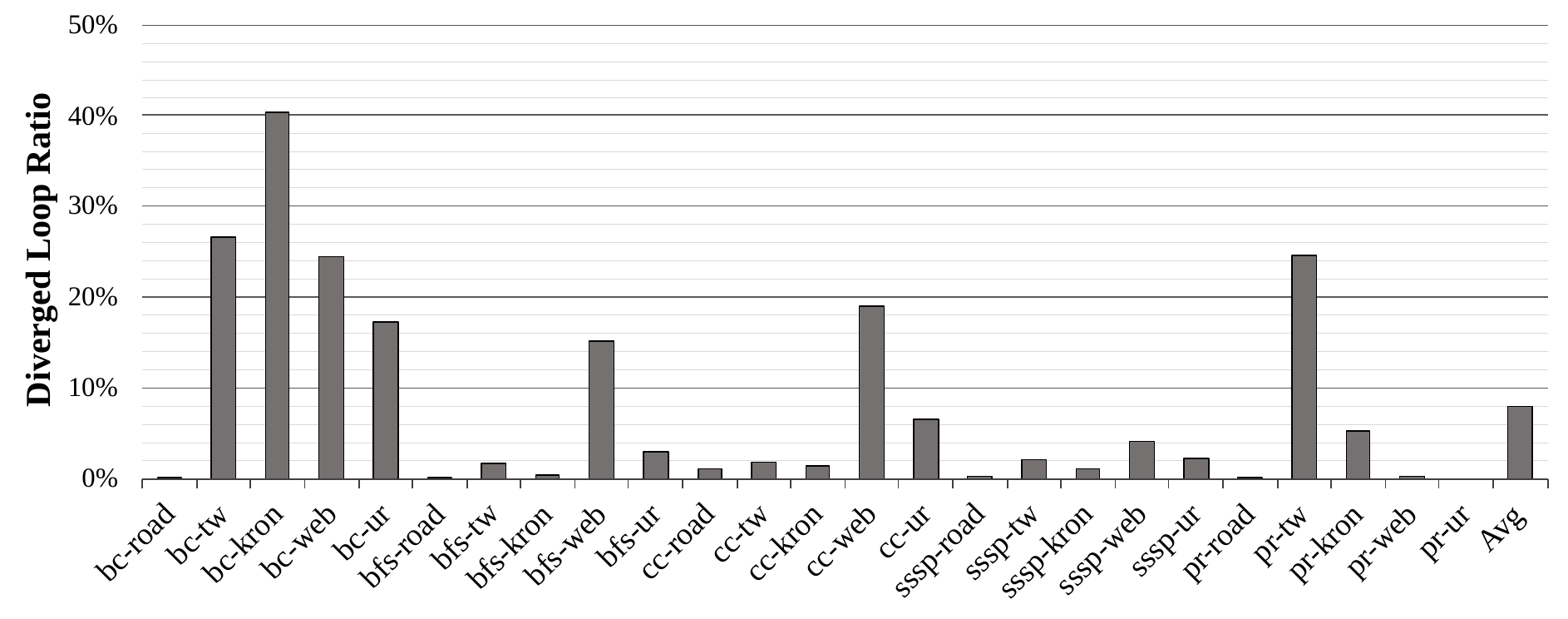}}
  \caption{
    History coverage limitations in the idealized 768-instruction DCE-HR baseline described in \cref{subsec:methodology}.
    Each bar shows the fraction of selected-loop iterations that encounter a required chain instruction absent from the recorded history, for one benchmark--input pair.
  }\label{fig:detailed_diverge_ratio}
\end{figure}

\Cref{fig:detailed_diverge_ratio} shows that required chain instructions are absent from the recorded history in approximately 10\% of selected-loop iterations on average, and more than 40\% for the worst benchmark--input pair.
This motivates collecting code beyond recent execution history.

Our dependence chain extractor (DCE) borrows the processor's fetch and decode stages to collect code along taken and not-taken paths and constructs chains with a dedicated hardware engine.
Storing each static instruction once makes buffer occupancy depend on the code footprint rather than dynamic instruction distance.
Reusing the extracted chain across iterations amortizes extraction cost.
Observed store--load matches supply memory dependencies unavailable from the fetched code.

Software-assisted approaches include BOSS~\cite{boss}, which uses compiler-generated backslices to precompute branch outcomes for the processor front end, and CRISP~\cite{crisp}, which identifies critical slices in software and prioritizes their execution.
Software analysis can cover more code without enlarging hardware tables for slice discovery.
DCE instead extracts chains at run time without software profiling or binary modification and uses them to pre-execute future loop iterations.

State-of-the-art runahead techniques include Decoupled Vector Runahead (DVR)~\cite{decoupled_vector_runahead}, which executes speculative vectorized iterations separately from the main thread on out-of-order cores, and Scalar Vector Runahead (SVR)~\cite{svr}, which replicates scalar instructions alongside normal execution on in-order cores.
We compare against DVR because it also targets out-of-order cores and similar workloads.
Although DVR efficiently vectorizes future iterations, useful pre-execution also depends on retaining the conditions that determine whether loads should execute.
DVR can omit the branches that guard its chain, issue prefetches beyond data-dependent loop exits, and fail to infer the loop bound.
DCE instead extracts reusable chains retaining relevant guards and exits within the captured region to avoid unnecessary requests.
We evaluate delinquent-load pre-execution against an idealized history-restricted baseline, DVR, and indirect prefetchers.
DCE achieves higher IPC than DVR on six of eight benchmarks.

\section{Proposed Method}\label{sec:method}

\subsection{Overview}

Unlike history-based approaches, DCE collects code regions through the processor's fetch and decode stages and analyzes their dependencies to construct chains.

Following prior work~[\citenum{branch_runahead}, \citenum{decoupled_vector_runahead}], retirement-stage detectors continuously track per-PC LLC misses\footnote{The detector can likewise track branch mispredictions to identify delinquent branches; this work evaluates only delinquent loads.} and identify loops from backward branches.
When no chain is active, DCE extracts a loop containing a recognized delinquent load once its observed iteration count meets the selection threshold.
The backward branch's target and PC define the loop entry and end, respectively.

\begin{figure*}[t]
  \centering
  \centerline{\includegraphics[width=0.95\linewidth]{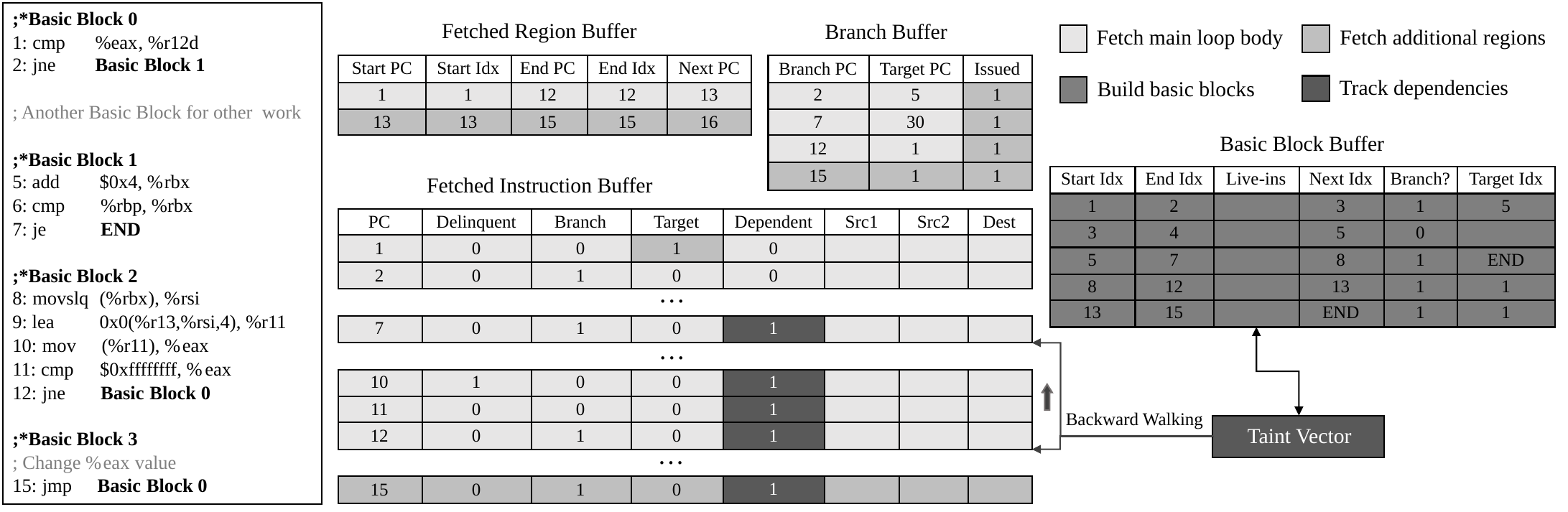}}
  \caption{DCE's extraction structures illustrated with a simplified \texttt{bc} loop and delinquent load 10.
  The region ending at instruction 15 is retained because it returns to the loop; instruction 7's target region is rejected, so its taken successor is marked \texttt{END}.
  Backward analysis selects instructions 5--12 and 15, omitting instructions 1--2 because both directions of branch 2 reach the same dependent instruction.}\label{fig:extraction}
\end{figure*}

Chain extraction works in three phases: (1) fetching and decoding the relevant code region; (2) partitioning the code region into basic blocks; and (3) constructing the dependence chains.
\cref{fig:extraction} presents the structure of DCE, which takes the start and end PCs of the target loop body as inputs.

\subsection{Fetching the Instructions}

When triggered, DCE halts instruction fetch of the core, waits for the fetch and decode stages (which it borrows) to drain, saves the front-end state required to resume normal execution (such as the next fetch PC), and redirects the fetch target to the loop entry.
Fetching proceeds in two phases: DCE first fetches all instructions within the target loop by following the fall-through (not-taken) path from the loop entry to the loop end,
and then examines the outside regions reachable through the taken targets of the recorded branches.
DCE decides whether to keep each additional region before exploring branch targets within it.

Each fetched instruction is decoded, and its PC, source registers, and destination register are stored in the fetched instruction buffer, along with fields marking whether it is a branch (for basic block partitioning) or delinquent.
Each encountered branch is recorded in the branch buffer with its PC, target PC, and an \texttt{Issued} bit initialized to zero.
Once the loop is fetched, its start and end PCs, their fetched instruction buffer indices, and the PC of the next sequential instruction (\texttt{Next PC}) are recorded in the fetched region buffer.

Next, DCE selects a branch buffer entry whose \texttt{Issued} bit is zero, sets the bit, and checks whether the target PC falls within any fetched region.
If it does, DCE sets the \texttt{Target} field of the corresponding fetched instruction buffer entry, marking the beginning of a basic block;
if not, DCE starts fetching that additional region.
The same procedure applies to the not-taken direction of the branch at the end of the main loop.
An additional region is kept only if it returns to an already retained region through an unconditional jump or sequential fall-through within 64 instructions.
  Otherwise, its entries are discarded without exploring further branch targets within it.
  Branches encountered in accepted regions are added to the branch buffer, and exploration continues until all remaining entries have their \texttt{Issued} bits set.
  The 64-instruction limit bounds each fetch attempt, while finite buffer capacities limit the total retained code.
  A region whose return path requires further conditional exploration may therefore be missed.
Indirect targets are unresolved by this static analysis.

\subsection{Breaking the Instructions into Basic Blocks}

Fetched regions contain multiple control-flow paths, so the nearest preceding writer in buffer order is not necessarily the producer used during execution.
DCE therefore partitions each region into basic blocks, within which instructions execute sequentially and backward dependency analysis is valid.
Dependencies between blocks are propagated along control-flow edges (\Cref{sec:chain_extraction}).
A block begins at a region entry, at an instruction marked \texttt{Target}, or immediately after a branch, and ends at a branch, immediately before another target, or at the region end.
The basic block buffer records the block's range in the fetched instruction buffer using \texttt{Start Idx} and \texttt{End Idx}, and its sequential and taken successors in \texttt{Next Idx} and \texttt{Target Idx}.
Branch targets come from the branch buffer; a region's final sequential successor comes from its recorded \texttt{Next PC}.
Successor PCs are mapped to fetched instruction indices; uncaptured successors are marked \texttt{END}, which terminates the pre-executed iteration.

\subsection{Extracting the Dependence Chain}\label{sec:chain_extraction}

DCE propagates register dependencies backward within blocks and records each block's live-ins: registers whose incoming values are needed by the extracted chain.
A block's live-ins depend on those of its successors, and loops can create cyclic dependencies.
DCE therefore processes blocks repeatedly in a fixed order, simplifying traversal control.
All live-in vectors start empty.
For each block, DCE reads the live-ins of its sequential successor and, if present, its taken successor through \texttt{Next Idx} and \texttt{Target Idx}.
Their bitwise OR initializes the taint vector, identifying register values the block must supply to subsequent chain instructions.
DCE then walks backward through the block to identify their producers.

An instruction is marked \texttt{Dependent} if it produces a tainted register, is delinquent, was marked in an earlier pass, or is a terminating branch controlling which dependent instructions execute next.
Branches that only bypass dependency-free code are omitted.
Dependent instructions propagate taint from destination to source registers; the vector at block entry becomes its live-ins.
Floating-point instructions are excluded and their destination registers left untainted.

Memory dependencies require run-time addresses and cannot be inferred from the fetched code alone.
DCE maintains two 32-entry tables at retirement: one records recent stores and their addresses, and the other records load--store pairs observed at the same address.
Successful matches refresh pair-table recency; insertion into a full table evicts the least recently matched pair.
Dependencies absent from recent address history may be missed.
When a load is newly marked dependent, DCE looks up its paired store and checks whether that store lies within the fetched regions.
If so, DCE marks the store dependent; a subsequent pass incorporates its source registers and their producers into the chain.

After the initial pass, blocks with unchanged merged successor live-ins are skipped unless a newly marked dependent store requires reanalysis.
Passes continue while live-ins change or dependent stores are newly marked.
Since the fetched instruction buffer contains metadata rather than micro-ops, DCE then re-fetches the retained regions and caches dependent micro-ops for pre-execution.

DCE targets frequently executed loops whose relevant code regions fit its structures, even within large programs.
Several delinquent loads can share a captured region, and different phases can reuse the same storage.
Coverage depends on the active regions rather than total program size; oversized regions or frequent switching among loops can reduce coverage and chain reuse.

\begin{figure}[t]
  \centering
  \centerline{\includegraphics[width=1.0\linewidth]{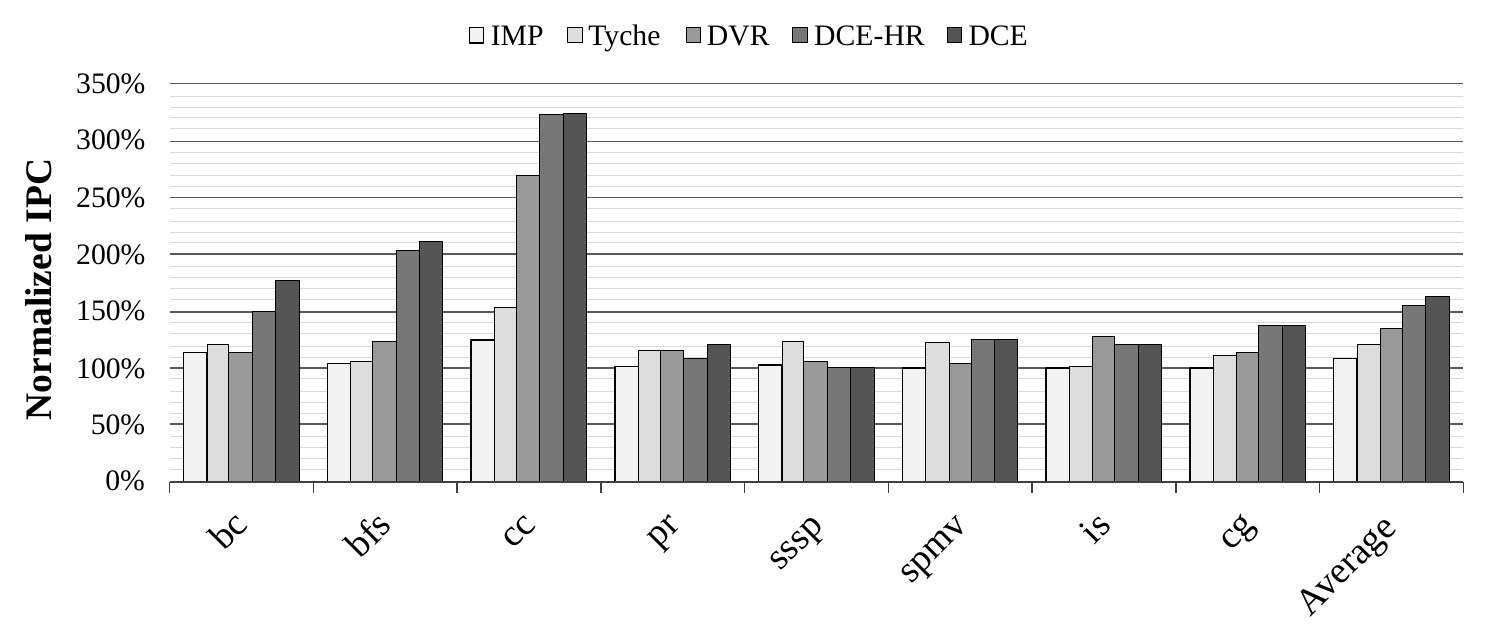}}
  \caption{IPC normalized to the out-of-order core with stride prefetching; 100\% denotes baseline performance.
  DCE-HR uses the same pre-execution engine as DCE but restricts instruction availability to a 768-instruction retirement-history buffer and assumes zero extraction latency.}\label{fig:ipc}
\end{figure}

\section{Evaluation}\label{sec:expr}

\subsection{Hardware Overhead}\label{subsec:hw-overhead}

DCE's 10.2\,KB storage comprises the delinquent detector (32 entries $\times$ 48 bits; 192\,B), loop detector (48 $\times$ 94 bits; 564\,B), fetched instruction buffer (768 $\times$ 51 bits; 4896\,B), fetched region buffer (16 $\times$ 116 bits; 232\,B), branch buffer (128 $\times$ 65 bits; 1040\,B), basic block buffer (64 $\times$ 64 bits; 512\,B), chain cache (64 entries of a 4-byte start address, 32 bytes of micro-ops, and 13-bit branch metadata; 2408\,B), and the load--store pair tables (608\,B).
This excludes the pre-execution engine's register sets and per-set store buffers.

\subsection{Methodology}\label{subsec:methodology}

\begin{table}[t]
  \centering
  \caption{Baseline Configuration.}{
    \resizebox{0.90\linewidth}{!}{
      {\renewcommand{\arraystretch}{1.0}
        \begin{tabular}{l l} %
          \toprule
          \multirow{3}{*}{Core}  & 4.0 GHz, out-of-order, 350-Entry ROB\\
          & 15-stage front-end \\
          & 5-wide fetch/dispatch/rename/commit\\[0.1cm]
          Functional units  & 4 Int ALU, 2 Int Mult/Div, 4 FP ALU, 4 LD/ST\\[0.1cm]
          SIMD units & 3 ALU, 2 shift, 2 add, 2 mul/div, 2 misc.\\[0.1cm]
          Branch Predictor  & 64KB TAGE-SC-L\\[0.1cm]
          Queue Sizes  & Issue (128), Load (128), Store (72) \\[0.1cm]
          L1 I-Cache  & 32KB, assoc 4, 2-cycle access\\[0.1cm]
          \multirow{2}{*}{L1 D-Cache}  & 32KB, assoc 8, 4-cycle access\\
          &  24MSHRs, stride prefetcher (16 degrees)\\[0.1cm]
          L2 Cache  & 256KB, assoc 8, 8-cycle access\\[0.1cm]
          L3 Cache  & 2MB, assoc 16, 30-cycle access\\[0.1cm]
          Memory  & DDR4-2400, 2 channels, 38.4GB/s \\
          \bottomrule
      \end{tabular}}\label{tab:conf}
    }
  }
\end{table}

We evaluate the proposed method using the gem5 simulator\cite{gem5-20:short}.  %
\cref{tab:conf} summarizes the baseline configuration.
We use 11 SIMD execution units with the same functional-unit counts as DVR\cite{decoupled_vector_runahead}, each operating on 512-bit vectors comprising eight 64-bit lanes.
We evaluate \texttt{bc}, \texttt{bfs}, \texttt{cc}, \texttt{pr}, and \texttt{sssp} from GAP\cite{gapbs}, \texttt{spmv} from HPCG\cite{hpcg}, and \texttt{cg} and \texttt{is} from the NAS parallel benchmarks\cite{nas:short}.
We apply SimPoint\cite{simpoint} to identify up to five representative regions per benchmark input, each containing 200 million instructions, preceded by a 50-million-instruction warm-up phase.
We report average performance using harmonic-mean speedup, calculated as equal-work speedup (EWS)\cite{ews}.

Once the chain is ready, pre-execution starts when the first instruction of the main loop body retires:
the architectural registers are checkpointed and distributed to 16 register sets, and loop induction registers (those modified only by add/sub-immediate instructions in the chain, as identified during dependency tracking) are adjusted per register set to represent successive iterations.
Chain instructions issue in order within each register set, sharing the ALUs and memory ports with the main core at lower priority.
A small per-register-set store buffer supports store-load forwarding.
For each register set, an iteration ends when pre-execution returns to the loop head or reaches \texttt{END}.
Because load pre-execution lacks a direct correctness signal, we re-synchronize the pre-execution engine with the main thread every 100K instructions.

The pre-execution engine starts with 128 iteration credits, matching the scalar-iteration count of DVR's 16 eight-lane vectors.
  Launching an iteration consumes one credit, and main-thread retirement of the selected loop-entry instruction returns one.
When no credits remain, new iterations wait while in-flight iterations continue.
Each returned credit launches the next iteration that has not yet been pre-executed; the iteration index is reset only at re-synchronization.

We compare DCE with history-restricted DCE (DCE-HR), an idealized 768-instruction history baseline using the same pre-execution engine and 128-credit limit.
The baseline uses DCE's dependence information from the full fetched region with zero extraction latency.
Its retired-instruction buffer fills from the loop entry and resets every 100K instructions~\cite{continuous_runahead}.
Pre-execution begins when the buffer is full and normally executes only instructions present in both the history buffer and DCE's chain.
During normal pre-execution, branches follow successors recorded in the history buffer.
If the history-window limit prevents a successor from being recorded or leaves a block incomplete, then execution only evaluates block-ending branches to follow control flow.
This comparison tests whether access to chain instructions beyond recent history improves pre-execution enough to offset DCE's extraction cost.

We compare DCE against DVR and the indirect hardware prefetchers IMP~\cite{imp} and Tyche~\cite{tyche}.
All configurations use the same core and memory hierarchy.
When the main program and pre-execution compete for the same execution unit, the main program is given priority.

\subsection{Results}

\cref{fig:ipc} compares the IPC of DCE, DCE-HR, DVR, IMP, and Tyche, normalized to the stride-prefetching baseline.
DCE achieves a $1.64\times$ speedup on average, compared with $1.35\times$ for DVR, $1.09\times$ for IMP, and $1.21\times$ for Tyche.

DCE outperforms DCE-HR by up to 19.1\% (6.0\% on average).
The gains are largest on benchmarks with high divergence ratios in \cref{fig:detailed_diverge_ratio}, such as \texttt{bc} and \texttt{pr}, consistent with capturing chain instructions missing from the history window.
DCE and DCE-HR perform similarly on \texttt{spmv} and \texttt{cg}, whose short dependence chains fit within the recorded history.

DCE outperforms DVR on six of eight benchmarks.
On \texttt{bc} and \texttt{bfs}, three interactions with control flow cause DVR to issue useless prefetches.
(i)~\emph{Omitted guard branches}: DVR begins its chain at a striding load and thus excludes the preceding branches, such as the visited-vertex check in \texttt{bfs}.
(ii)~\emph{Prefetching past early exits}: DVR vectorizes an inner loop up to its inferred bound, so lanes beyond a data-dependent early exit still issue loads, as in the frontier-neighbor search in \texttt{bfs}, whereas DCE pre-executes the inner loop sequentially within each outer-loop iteration and stops at the exit.
(iii)~\emph{Loop-bound inference failure}: DVR infers the bound from the compare instruction feeding the first backward branch and vectorizes its maximum of 128 iterations when the inference fails, as in \texttt{bc}, where this instruction is a visited-vertex check.
DCE retains these branches and achieves $2.0$--$3.8\times$ the IPC of DVR in representative SimPoint regions of \texttt{bc} and \texttt{bfs}.

DVR performs best on loops with unconditional indirect accesses, where vectorized pre-execution achieves high memory-level parallelism (MLP).
In the SimPoint region of \texttt{is} where every key unconditionally increments a counter, DVR achieves $2.46\times$ compared with $1.86\times$ for DCE, with about $1.5\times$ as many outstanding L1 data cache misses as DCE.
On \texttt{sssp}, DVR also fails to infer the loop bound, but still increases MLP and improves performance on four of five inputs.
In contrast, DCE performs best on graph traversals with data-dependent control flow, such as \texttt{bc} and \texttt{bfs}.

Tyche is competitive with DCE on \texttt{spmv} ($1.22\times$ versus $1.25\times$), whereas IMP and Tyche achieve $1.04\times$ and $1.05\times$ on \texttt{bfs}, compared with $2.12\times$ for DCE.

On \texttt{is}, the 128-credit limit improves performance by reducing useless prefetches and memory traffic, which indicates that running too far ahead prefetches data too early.

The fraction of pre-executed iterations reaching \texttt{END}, including normal loop exits, ranges from below 0.1\% to 15.1\% outside \texttt{cg}, so most iterations stay within the captured chain.
For \texttt{cg}, it reaches 97.1\% because speculative indices frequently pass the captured row bound and exit after issuing loads.
Such exits therefore do not prevent effective pre-execution: DCE still achieves $1.38\times$ on \texttt{cg}.

\section{Conclusion}

We propose DCE to overcome the limited instruction coverage of history-based dependence-chain extraction for runahead execution.
DCE collects code through the processor front end to construct reusable dependence chains that retain relevant data and control dependencies.
With approximately 10.2~KB for the structures listed in \cref{subsec:hw-overhead}, DCE improves performance by up to 19.1\% (6.0\% on average) over DCE-HR, an idealized baseline restricted to a 768-instruction history window, and outperforms DVR on six of eight benchmarks, including graph traversals with data-dependent control flow.
DVR performs better on the other two, where its vectorized pre-execution achieves higher MLP.

\footnotesize
\bibliographystyle{ieeetr}
\bibliography{main}

\end{document}